\documentclass[pdflatex,sn-mathphys-num,iicol]{sn-jnl}

\usepackage{amsmath,amsfonts,amssymb}
\usepackage{array}
\usepackage{textcomp}
\usepackage{xurl}
\usepackage{graphicx}
\usepackage{booktabs,multirow}
\usepackage{tabularx}
\usepackage{makecell}
\usepackage{placeins}
\DeclareRobustCommand{\authororcid}[1]{\texorpdfstring{\href{https://orcid.org/#1}{\mbox{\scriptsize ORCID}}}{}}

\DeclareRobustCommand{\mldsa}{ML\mbox{-}DSA}
\DeclareRobustCommand{\mlkem}{ML\mbox{-}KEM}

\newcommand{\ci}[2]{[#1,\,#2]}
\newcommand{\zenododoi}{\href{https://doi.org/10.5281/zenodo.24856992}{doi:10.5281/zenodo.24856992}}
\newcommand{\zenodoconcept}{\href{https://doi.org/10.5281/zenodo.23977850}{doi:10.5281/zenodo.23977850}}

\begin{document}
\title[Predicting transport-induced latency thresholds]
{Predicting transport-induced latency thresholds in post-quantum TLS 1.3 and QUIC handshakes}
\author[1]{\fnm{David Rive} \sur{Tolokoum}}

\author[2]{\fnm{Yve Bruno} \sur{Mbezoa}}

\author[1]{\fnm{Herv\'e Tal\'e} \sur{Kalachi}\,
\authororcid{0000-0002-2590-4159}}
\affil[1]{\orgdiv{Department of Computer Engineering}, \orgname{National Advanced School of Engineering (NASEY), University of Yaound\'e 1}, \orgaddress{\city{Yaound\'e}, \country{Cameroon}}}
\affil[2]{\orgdiv{Department of Computer Science, Faculty of Sciences}, \orgname{University of Yaound\'e 1}, \orgaddress{\city{Yaound\'e}, \country{Cameroon}}}

\abstract{The integration of post-quantum cryptography into secure communication protocols increases handshake-message sizes and computational demand, but its impact on latency depends on the underlying transport mechanisms. This study develops and experimentally evaluates implementation-aware models for predicting transport-induced latency thresholds in Transport Layer Security (TLS)~1.3 and QUIC handshakes. Using a controlled testbed, we combine 343,800 baseline connection attempts with certificate-size sweeps and transmission-capacity interventions. Quantitative predictions are established before the corresponding timing measurements. For TLS, a model accounting for OpenSSL write boundaries and Transmission Control Protocol (TCP) segment occupancy accurately locates the first latency transition across four combinations of maximum transmission unit and initial congestion window. For QUIC, a calibrated first-burst model predicts a threshold displacement of 3,529 certificate bytes when the initial client flight increases from 2,440 to 3,660 bytes. Experimental results confirm a reduction of approximately one round-trip time at all five pre-specified discriminating certificate sizes, although the subsequent-round approximation fails in both evaluated QUIC families. Complementary experiments demonstrate that session resumption and certificate compression yield substantial latency benefits when they change the transmission regime, while computational bottlenecks and connection failures may persist under concurrent load. These findings establish an experimentally validated methodology for predicting transport-induced latency thresholds and assessing their operational implications for post-quantum secure communication systems.}


\maketitle

\section{Introduction}
\label{sec:intro}

The transition to post-quantum cryptography presents a major engineering challenge for secure communication networks, where the replacement of conventional public-key mechanisms must preserve service performance and availability. The standardization of the Module-Lattice-Based Key-Encapsulation Mechanism (ML-KEM) and the Module-Lattice-Based Digital Signature Algorithm (ML-DSA) in August 2024, followed by the selection of the code-based Hamming Quasi-Cyclic (HQC) mechanism for standardization in March 2025, provides a foundation for this migration \cite{nist203,nist204,nist_hqc2025}. On December~3, 2026, the National Institute of Standards and Technology (NIST) reaffirmed its confidence in its post-quantum standards and called for accelerated migration, particularly for critical and high-risk systems, while announcing its intention to adopt a more aggressive timeline for phasing out quantum-vulnerable encryption standards \cite{nist_statement2026}.

Transport Layer Security (TLS)~1.3 and QUIC are central to this transition \cite{rfc9846,rfc9000,rfc9001}. Integrating post-quantum authentication and key establishment into these protocols affects both handshake-message sizes and endpoint processing costs. However, larger messages do not necessarily incur proportionally higher latency. An authentication message may have little effect on the delay-dependent component when it fits within the initial transmission capacity, whereas a small increase in certificate-chain size may require an additional feedback-dependent transmission round, introducing a penalty of approximately one round-trip time (RTT) even without packet loss.

Previous studies have established that the larger authentication
and key-establishment messages introduced by post-quantum
cryptography may require additional transmission rounds in
TLS~1.3 \cite{sikeridis2020,sikeridis2020conext,
kampanakis2024,sosnowski2023}.
Sosnowski et al.~\cite{sosnowski2023} identified the influence
of OpenSSL buffering on handshake performance, while Chou and
Cao~\cite{chou2026} experimentally observed discrete latency
transitions under controlled certificate-size variations.
El-Hajj~\cite{elhajj2026} modeled wide-area performance from
measured TLS message sizes and a nominal TCP initial window,
whereas Zhao~\cite{zhao2026} localized TCP segmentation
boundaries through adjacent-MTU measurements.
These studies establish the importance of transmission capacity,
but leave open the quantitative prediction of certificate-size
thresholds when implementation-specific write boundaries produce
partially filled TCP segments.

In QUIC, the relationship between certificate-chain sizes,
client Initial sizes, and amplification constraints has been
investigated in operational deployments
\cite{nawrocki2022}. M\"ucke et al.~\cite{muecke2024}
further demonstrated the influence of acknowledgement behavior
on handshake latency, while previous post-quantum evaluations
characterized the performance implications of cryptographic
integration in QUIC and TLS
\cite{raavi2022,kempf2024,rigon2025,montenegro2026}.
Our work addresses a complementary problem: predicting the
certificate-size threshold at which an additional
feedback-dependent transmission round becomes necessary,
and quantitatively evaluating its displacement under controlled
changes in initial transmission capacity. For QUIC, this
prediction is evaluated using an enlarged initial client flight
while retaining the server cryptographic configuration.

Our experimental approach combines a randomized baseline campaign of 343{,}800 connection attempts with controlled certificate-size sweeps and interventions on TCP initial congestion windows and QUIC initial client-flight sizes. Predictions derived from implementation behavior and packet-size calibration are frozen before the corresponding timing measurements. For TLS, the proposed write-aware model locates the first latency transition within the observed certificate-size intervals across all four tested combinations of MTU and initial congestion window. For QUIC, a calibrated empirical first-burst model predicts the displacement of the first transition when the initial client flight is enlarged without changing the server's cryptographic configuration. The pre-registered between-arm analysis identifies a reduction of approximately one RTT equivalent at all five discriminating certificate sizes, supported by a post hoc paired analysis. However, the subsequent-round approximation fails to locate the second transition in both evaluated QUIC families.

Complementary experiments on session resumption, certificate compression, and concurrent server load examine the operational consequences of these transmission regimes. They show that communication savings yield substantial RTT-dependent latency benefits when they change the transmission regime, while computational bottlenecks and connection failures may remain. The contribution of this study is thus a quantitative, experimentally validated approach to predicting transport-induced latency thresholds and assessing their implications for post-quantum communication services, with numerical results specific to the evaluated implementations.

\section{Experimental methodology}
\label{sec:design}

\subsection{Experimental testbed}
\label{subsec:testbed}

The experimental environment consists of two Docker containers running Ubuntu~24.10 on a physical host equipped with an Intel Core i5-8250U processor (four physical cores, eight logical CPUs) and 23\,GiB of memory. For latency measurements, each endpoint is assigned a separate physical core and its two logical threads. The host operates on AC power with the CPU governor set to \texttt{performance} and turbo boost disabled. The Linux kernel version is 6.8.0-146, except for the final baseline block, which uses version 6.8.0-147.

TLS~1.3 uses a post-quantum fork of OpenSSL~3.4 \cite{openssl_pq_fork} (commit \texttt{e7ac728c}, 7 April 2025), while QUIC uses a post-quantum MsQuic fork \cite{msquic_pq_fork} (commit \texttt{6b7302f8}, 30 October 2025), both published by J.~A. Montenegro Montes. Both rely on liboqs~0.12.0 \cite{liboqs_hqc} and oqs-provider~0.8.0 \cite{oqs_provider}, including the portable round-four HQC implementation.

\begin{figure*}[t]
    \centering
    \includegraphics[width=0.88\textwidth]{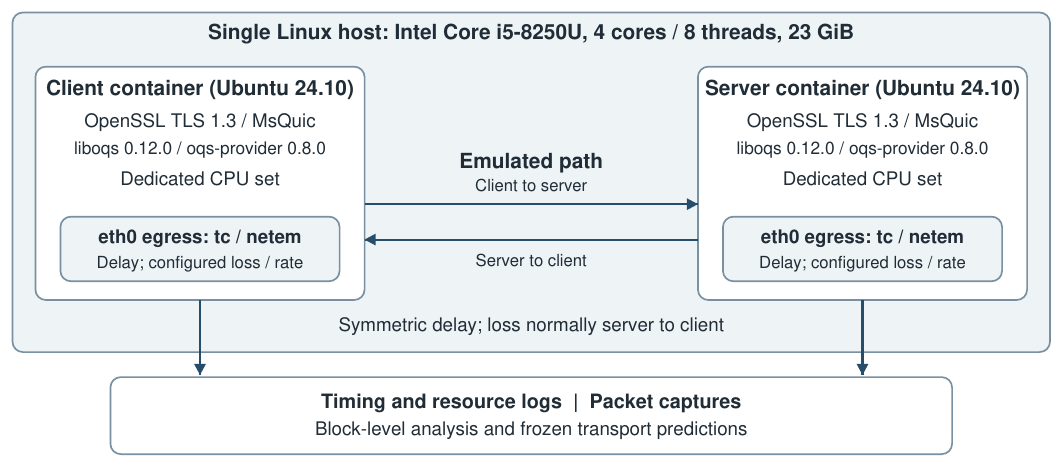}
    \caption{Experimental architecture. Client and server execute in separate containers with disjoint CPU allocations and controlled network impairments. Timing measurements, resource counters, and packet captures support the statistical analysis and transport-model validation.}
    \label{fig:testbed}
\end{figure*}

As illustrated in Fig.~\ref{fig:testbed}, network impairments are applied using Linux \texttt{tc}/\texttt{netem} on container egress interfaces. Propagation delay is symmetric, while packet loss is applied server-to-client by default. The queue limit is 1,000 packets, without artificial jitter. The egress rate is fixed at 100\,Mbit/s in all campaigns, as recorded in the block manifests; bandwidth is not varied. TCP congestion control and pacing are left unchanged, and the active congestion-control algorithm is not recorded.

\subsection{Cryptographic configurations and network conditions}
\label{subsec:configurations}

The baseline evaluation covers 42 authentication and key-establishment combinations organized into three cryptographic parameter groups (L1, L3, and L5). Classical authentication uses Ed25519, ECDSA P-384, and ECDSA P-521, while post-quantum authentication uses \mldsa{}-44, \mldsa{}-65, and \mldsa{}-87, respectively. Key establishment includes classical elliptic-curve mechanisms, pure post-quantum KEMs, and hybrid constructions. These groups organize comparisons rather than establish the security of complete deployments.

The targeted experiments primarily compare ECDSA P-384 and \mldsa{}-65 with X448+\mlkem{}-768 or pure HQC-192. The former hybrid group is specific to the evaluated stack and differs from those specified in RFC~10024 \cite{rfc10024}. Additional threshold experiments use X25519+\mlkem{}-512 and HQC-128. Mutual certificate authentication is evaluated in TLS only.

Three reference network profiles are considered: Ideal (0\,ms RTT, no loss), Moderate (125.02\,ms, 1.3\,\% loss), and Degraded (167.04\,ms, 1.5833\,\% loss). The latter two are parameterized from ICMP echo sessions recorded on the MTN and Orange 4G networks in Yaound\'e in August 2026 (available in the repository \cite{artifact_repo}) and reproduced through local emulation, with a one-way delay equal to half the RTT. Separate experiments vary RTT and nominal loss independently. The principal threshold experiments use configured RTTs of 50 and 150\,ms without packet loss.

\subsection{Experimental campaigns}
\label{subsec:campaigns}

Table~\ref{tab:design} summarizes the seven experimental campaigns, each organized into 20 blocks per family or arm. Campaign~A provides the exploratory observations motivating the models, campaigns~S--S3 evaluate quantitative threshold predictions, and campaigns~B1--B3 examine their operational implications.

\begin{table*}[t]
    \centering
    \small
    \setlength{\tabcolsep}{5pt}
    \caption{Experimental campaigns and measurement volumes. Timing and packet-capture observations are collected separately in S--S3. B3 records correspond to load intervals rather than individual connections.}
    \label{tab:design}

    \begin{tabularx}{\textwidth}{@{}l
        >{\raggedright\arraybackslash}p{2.8cm}
        >{\raggedright\arraybackslash}X
        >{\raggedright\arraybackslash}p{3.3cm}@{}}

        \toprule
        \textbf{ID} &
        \textbf{Campaign} &
        \textbf{Experimental factors} &
        \textbf{Measurement volume} \\
        \midrule

        A & Baseline evaluation &
        Cryptographic configurations, network profiles, RTT, loss, certificate sizes, chain depth, and MTU &
        343,800 attempts; 24,440 visits \\

        S & Certificate-size sweep &
        Four TLS and QUIC families with controlled certificate sizes &
        21,200 timings; 2,800 captures \\

        S2 & Capacity interventions &
        TCP initial windows of four and twenty segments; QUIC with HQC-128 &
        18,000 timings; 2,200 captures \\

        S3 & ClientHello intervention &
        Original and enlarged QUIC client flights with unchanged server cryptographic configuration &
        10,400 timings; 1,200 captures \\

        B1 & Session resumption &
        Full and resumed handshakes under varying RTT and loss &
        28,400 connection records \\

        B2 & Certificate compression &
        TLS compression algorithms, chain depth, and padded classical controls &
        44,400 connection records \\

        B3 & Concurrent server load &
        One logical server CPU; 1--64 concurrent clients &
        1,280 load-level records \\

        \bottomrule
    \end{tabularx}
\end{table*}

Campaign~A uses independently randomized visit orders within blocks and sentinel configurations to monitor temporal drift. Each visit corresponds to one scheduled client execution and produces 5, 10, or 25 connection attempts. The campaign includes both the main three-profile comparison and targeted experiments with approximately size-matched classical authentication controls.

Campaign~S varies the DER-encoded size of classical certificate chains through non-critical extensions while retaining the signature and key-establishment mechanisms within each family. The two TLS families use ECDSA P-384 with X448+\mlkem{}-768 at MTUs of 1500 and 1280 bytes. The two QUIC families use ECDSA P-384 with X448+\mlkem{}-768 and Ed25519 with X25519+\mlkem{}-512. Each family includes an unpadded classical reference and an unpadded post-quantum configuration to assess the applicability of the padded-certificate results to actual post-quantum authentication.

Campaign~S2 modifies the TCP initial window from ten segments to four or twenty at MTU~1500. Its QUIC experiment introduces HQC-128, increasing the initial client flight but also changing the server key-establishment material. To separate these effects, campaign~S3 introduces a 1,450-byte private ClientHello extension while retaining X448+\mlkem{}-768 and the server credentials. The two client builds are evaluated using interleaved blocks and a common certificate-size grid.

Campaign~B1 compares full and ticket-resumed handshakes while retaining ephemeral key establishment. Campaign~B2 evaluates zlib, Brotli, and Zstandard certificate compression in TLS \cite{rfc8879}, using redundantly padded classical certificates as positive controls. Actual transmission of compressed certificate messages is distinguished from compression configuration. The feature is disabled in the evaluated QUIC build.

Campaign~B3 allocates one logical CPU to the server and uses a closed-loop workload with $\{1,2,4,8,16,32,64\}$ client workers, each initiating a connection when its preceding attempt terminates. Measurements retain the central 16 seconds of each 20-second load interval. The multithreaded TLS server is checked against the stock sequential server at concurrency one. Load levels with client CPU utilization exceeding 85\,\% of allocated capacity are excluded.

\subsection{Measurements and statistical analysis}
\label{subsec:stats}

The primary latency metric is application-ready time, measured from connection initiation to completion of a request--response exchange (31 bytes in TLS and 100 bytes in QUIC). Protocol-specific handshake timers provide complementary measurements: the TLS timer includes TCP establishment, whereas the QUIC timer uses the endpoint reported by MsQuic. Communication costs are characterized using received-byte counters and packet captures. CPU time and peak memory are obtained from per-visit cgroup measurements, including protocol and harness processing. Under load, we measure successful throughput, server CPU utilization, and connection-failure proportions, together with marginal CPU demand estimated from eligible unsaturated load levels.

The experimental block is the unit of inference. Campaign~A uses block means and estimates authentication latency slopes over RTTs of 50, 100, and 150\,ms. Campaigns~B1 and B2 use block medians, with B1 slope estimation additionally including nominal zero RTT. For the threshold experiments, let $M_b(x,R)$ denote the median application-ready time in block $b$ at DER-encoded certificate-chain size $x$ (in bytes) and configured RTT $R$ (in milliseconds), and let $x_0$ denote the size of the unpadded classical reference chain. Let $B=20$ be the number of blocks and $R_1=50$\,ms and $R_2=150$\,ms the two configured RTTs. The within-block contrast and estimated slope are

\begin{align}
    D_b(x,R)
        &= M_b(x,R)-M_b(x_0,R),
        \label{eq:block_contrast}\\
    \hat{k}(x)
        &= \frac{1}{B}\sum_{b=1}^{B}
        \frac{D_b(x,R_2)-D_b(x,R_1)}{R_2-R_1}.
        \label{eq:slope}
\end{align}

A slope close to one corresponds to an additional RTT equivalent in the latency contrast, but does not by itself identify the underlying transport mechanism. Packet captures provide complementary evidence.

Pointwise 95\,\% percentile bootstrap intervals are obtained by resampling complete blocks, using 2,000 replicates for A, 4,000 for B1--B3, and 10,000 for S--S3. Common resampling indices preserve dependence between certificate-size cells and their shared reference within each threshold family. A cell supports an integer prediction $k$ when its entire interval lies within $[k-0.25,k+0.25]$. The registered family-level criteria for S and S2 require at least 80\,\% of discriminating point estimates within their tolerance bands, with a lower bootstrap bound of at least 0.60 for this proportion. Observed thresholds are bracketed by adjacent tested sizes on successive latency plateaus.

For S3, the registered between-arm analysis estimates treatment-minus-control slope differences. Each arm's standard error is approximated by its 95\,\% interval width divided by 3.92, and the standard errors are combined under an independence approximation. The prediction of $-1$ is supported when the resulting interval lies entirely within $[-1.25,-0.75]$. Temporally matched block contrasts and consecutive-block resampling provide post hoc robustness checks (Section~\ref{subsec:threshold_robustness}).

Campaign~A is treated as exploratory because its analysis plan was not timestamped before data collection. For S--S3, packet-size calibration precedes the freezing of model constants, predictions, target sizes, and decision criteria before the corresponding timing experiments. Each freeze is committed and tagged in the repository (\texttt{prereg-S}, \texttt{prereg-S2-TLS\_IW4}, \texttt{prereg-S2-TLS\_IW20}, \texttt{prereg-S2-QUIC\_C}, \texttt{prereg-S3}) \cite{artifact_repo}. The TLS phase-0 acceptance criterion was moved from zero to 50\,ms RTT before any duration was read, because the flight-boundary detector is blind at zero RTT; the other departures from the registered protocols are reported with the corresponding results. Since calibration already disfavored window-only QUIC accounting, the subsequent measurements evaluate the quantitative accuracy of the calibrated predictions rather than independently identify the transmission constraint.

In campaign~A, 80 attempts from eight visits are excluded because of an incorrect CPU governor. Among the remaining 343,720 attempts, 143 fail to complete the application exchange (61 TLS and 82 QUIC), while all 189,000 attempts in the main three-profile comparison succeed. Long successful exchanges are retained, and failures are counted separately. TCP offloading affects the realized loss process in the baseline TLS measurements, so the corresponding loss comparisons remain descriptive.

The calibration records, frozen predictions, pre-registrations, and analysis scripts are archived in the project repository \cite{artifact_repo}, and the raw experimental data in a versioned Zenodo deposit \cite{dataset2026}. The reported confidence intervals characterize repeatability across experimental blocks on the evaluated host, rather than variability across independent implementations, hardware platforms, or operational network paths.

\section{Modeling transport-induced latency thresholds}
\label{sec:model}

We distinguish a segmentation threshold, at which a message requires an additional transport segment, from a transmission-round threshold, at which the available transmission capacity is exhausted and the remaining data must wait for feedback. Crossing the latter can introduce additional RTT-dependent latency even without packet loss. We develop implementation-aware predictors of these transitions in TLS and QUIC, motivated by the exploratory baseline measurements and calibrated using packet-size observations before the controlled timing experiments. Unless otherwise specified, model quantities are defined for a fixed protocol, cryptographic configuration, and transport setting; dependence on these parameters is suppressed for readability. The unpadded post-quantum controls constitute distinct authentication configurations, not merely different certificate sizes within a classical family. Throughout the paper, scalar quantities are denoted by non-bold italic symbols, vectors by bold lowercase letters, and descriptive subscripts by upright characters.

\subsection{Latency contrasts and transmission regimes}
\label{subsec:latency_model}

For a fixed protocol and key-establishment configuration, let $t_a(R)$ denote the application-ready time associated with authentication mechanism $a$ at configured RTT $R$. Under loss-free conditions, the latency contrast between post-quantum and classical authentication is approximated by

\begin{align}
    D(R)&=t_{\mathrm{PQ}}(R)-t_{\mathrm{cl}}(R),
    \label{eq:D}\\
    D(R)&\approx\alpha+kR,
    \label{eq:latency_model}
\end{align}

where $\alpha$ collects approximately RTT-independent differences, including cryptographic processing, protocol handling, and serialization costs, while $k$ represents the difference in modeled feedback-dependent transmission rounds.

\begin{figure*}[t]
    \centering
    \includegraphics[width=0.88\textwidth]
    {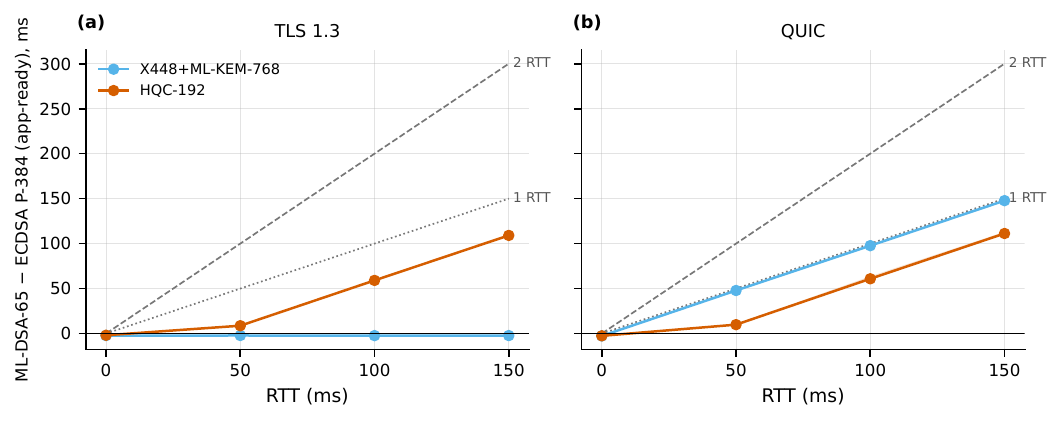}
    \caption{Application-ready latency contrast between
    \mldsa{}-65 and ECDSA P-384 in TLS and QUIC under
    loss-free conditions. Points represent means of
    within-block contrasts with pointwise 95\,\%
    block-bootstrap intervals. Dotted lines indicate
    one and two RTT equivalents.}
    \label{fig:penalty}
\end{figure*}

Figure~\ref{fig:penalty} motivates this representation. With X448+\mlkem{}-768, replacing ECDSA P-384 with \mldsa{}-65 produces slopes of $0.001$ (95\,\% CI: $[-0.001,0.003]$) in TLS and $1.000$ ($[0.997,1.003]$) in QUIC. With HQC-192, the corresponding slopes are $1.002$ ($[0.993,1.012]$) and $1.011$ ($[0.960,1.056]$). These estimates use RTTs of 50, 100, and 150\,ms, although the authentication contrast is negative at nominal zero RTT in all four configurations. Padding an ECDSA certificate chain to approximately 8,700 bytes reproduces much of the QUIC delay-dependent contrast, supporting a message-size explanation without establishing exact equivalence of record and datagram boundaries.

For HQC-192, the zero-RTT measurements suggest partial overlap between processing and communication, described approximately by

\begin{equation}
    D(R)\approx D(0)+k\max\{0,R-\tau_{\mathrm{ov}}\},
    \label{eq:overlap}
\end{equation}

where $\tau_{\mathrm{ov}}$ represents an apparent overlap duration. This descriptive relation neither identifies the underlying operation nor enters the calibration of the controlled threshold predictors.

Let $r(x)$ denote the predicted number of additional feedback rounds required for a server flight with certificate-chain size $x$. Relative to the unpadded reference chain of size $x_0$, the predicted slope is

\begin{equation}
    k(x)=r(x)-r(x_0),
    \label{eq:k}
\end{equation}

where $k(x)$ is integer-valued, whereas its experimental counterpart $\hat{k}(x)$, estimated using Eq.~\eqref{eq:slope}, is real-valued. The modeling objective is to determine where $r(x)$ changes.

\subsection{TLS record serialization and segment occupancy}
\label{subsec:tls_model}

The initial TCP transmission capacity depends on the congestion window, the effective segment payload, and the grouping of TLS records into socket writes. Building on the buffering behavior identified in \cite{sosnowski2023}, we reconstruct the record sequence of the evaluated OpenSSL implementation as shown in Table~\ref{tab:tls_record_sizes}. Here, $x$ denotes the total DER-encoded certificate-chain size, $n_{\mathrm{cert}}$ the number of certificates, $s_{\mathrm{K}}$ the server key-share length, $s_a$ the handshake signature length, and $\lambda$ the Finished hash length.

\begin{table}[t]
    \centering
    \small
    \caption{Modeled TLS record lengths in bytes.}
    \label{tab:tls_record_sizes}
    \begin{tabular}{@{}lc@{}}
        \toprule
        \textbf{TLS record} & \textbf{Length} \\
        \midrule
        ServerHello         & $95+s_{\mathrm{K}}$ \\
        ChangeCipherSpec    & $6$ \\
        EncryptedExtensions & $28$ \\
        Certificate         & $x+30+5n_{\mathrm{cert}}$ \\
        CertificateVerify   & $s_a+30$ \\
        Finished            & $26+\lambda$ \\
        \bottomrule
    \end{tabular}
\end{table}

Writing $L_{\mathrm{C}}=x+30+5n_{\mathrm{cert}}$ for the initial Certificate-record length, the frozen reconstruction accounts for record fragmentation as follows:

\begin{align}
    F_{\mathrm{TLS}}^{(0)}(x)
        &=215+5n_{\mathrm{cert}}+\lambda+s_{\mathrm{K}}+x+s_a,
        \label{eq:tls_unfragmented}\\
    n_{\mathrm{C}}
        &=\max\left\{1,
        \left\lceil\frac{L_{\mathrm{C}}-21}{16{,}385}\right\rceil
        \right\},
        \label{eq:tls_record_count}\\
    F_{\mathrm{TLS}}(x)
        &=F_{\mathrm{TLS}}^{(0)}(x)+22(n_{\mathrm{C}}-1).
        \label{eq:tls_flight}
\end{align}

Each additional encrypted record contributes 22 bytes of overhead. Non-final Certificate records are assigned 16,406 bytes, with the remaining bytes assigned to the final record. These expressions preserve the fragmentation convention of the frozen predictor rather than specify a general TLS~1.3 serialization rule.

The reconstructed records are processed sequentially through the 4,096-byte OpenSSL write buffer. Records fitting within the remaining capacity are retained; otherwise, the buffer is filled and flushed. A remainder of at least 4,096 bytes is written directly, while a smaller remainder is retained. The final flush produces the ordered sequence of socket writes $\mathbf{u}(x)=(u_1(x),\ldots,u_{n_{\mathrm{w}}(x)}(x))$, where $n_{\mathrm{w}}(x)$ denotes the number of writes and $\sum_{i=1}^{n_{\mathrm{w}}(x)}u_i(x)=F_{\mathrm{TLS}}(x)$.

Let $m$ denote the effective TCP segment payload and $w$ the initial congestion window in segments. The nominal byte-based and separate-write segment demands are

\begin{align}
    N_{\mathrm{byte}}(x)
        &=\left\lceil
        \frac{F_{\mathrm{TLS}}(x)}{m}
        \right\rceil,
        \label{eq:tls_byte_segments}\\
    N_{\mathrm{sep}}(x)
        &=\sum_{i=1}^{n_{\mathrm{w}}(x)}
        \left\lceil\frac{u_i(x)}{m}\right\rceil.
        \label{eq:tls_write_segments}
\end{align}

The second expression models a packetization regime in which partially filled segments from separate socket writes are not subsequently coalesced. Since $N_{\mathrm{sep}}(x)\geq N_{\mathrm{byte}}(x)$, the corresponding first-transition predictions satisfy

\begin{align}
    x_{\mathrm{byte}}^{*}
        &=\min\{x\in\mathbb{Z}_{\geq x_0}:N_{\mathrm{byte}}(x)>w\},
        \label{eq:tls_byte_threshold}\\
    x_{\mathrm{write}}^{*}
        &=\min\{x\in\mathbb{Z}_{\geq x_0}:N_{\mathrm{sep}}(x)>w\}
        \leq x_{\mathrm{byte}}^{*},
        \label{eq:tls_write_threshold}
\end{align}

assuming that the unpadded reference flight fits within the initial window.

For example, with X448+\mlkem{}-768, ECDSA P-384, a single certificate, $m=1{,}448$ bytes, and $w=10$, a chain of 11,476 bytes produces reconstructed writes of 4,096, 8,688, and 207 bytes, occupying three, six, and one segments. Increasing the chain by one byte increases the second write to 8,689 bytes and the total segment demand to eleven, leaving 207 bytes queued. Although the resulting 12,992-byte flight remains below the nominal capacity of 14,480 bytes, the write-aware predictor places the transition at 11,477 certificate bytes, compared with 12,966 bytes under nominal byte accounting. These adjacent-size values are model outputs rather than experimental measurements.

The controlled experiments use effective segment payloads of 1,448 and 1,228 bytes at MTUs of 1500 and 1280, respectively, and initial windows of four, ten, and twenty segments. RFC~6928 provides the background for the initial-window configuration \cite{rfc6928}; the write-to-segment mapping remains implementation-specific.

\subsection{QUIC first-burst capacity and packet accounting}
\label{subsec:quicaccount}

Before client address validation, QUIC limits server transmission to three times the qualifying bytes received from the client \cite{rfc9000}. Congestion control independently limits congestion-controlled data in flight \cite{rfc9002}. These constraints need not use identical accounting units or correspond directly to UDP payload totals measured over an arbitrary capture interval.

Let $B_0$ denote the total UDP payload in client datagrams preceding the first server response. We represent the empirical first-burst capacity and charged server-flight size by

\begin{align}
    C_0(B_0)
        &=\min\{3B_0-\delta,W_0\},
        \label{eq:cap}\\
    F_{\mathrm{QUIC}}(x)
        &=\rho(A_0+s_{\mathrm{K}}+s_a+x)+\beta,
        \label{eq:flight}
\end{align}

where $A_0=267$ bytes, $\rho=1.037$ is a dimensionless scale factor, $\delta=28$ bytes, and $W_0=12{,}200$ bytes for the evaluated 1,220-byte datagram setting. The fixed overhead and scale factor originate from baseline packet measurements, while $\beta$ is a configuration-dependent calibration correction (Table~\ref{tab:quic_calibration}).

\begin{table}[t]
    \centering
    \small
    \setlength{\tabcolsep}{4pt}
    \caption{QUIC calibration parameters in bytes.
    The correction $\beta$ applies to modeled charged
    traffic rather than necessarily to the complete
    observed server flight.}
    \label{tab:quic_calibration}
    \begin{tabular}{@{}lrrr@{}}
        \toprule
        \textbf{Configuration} & $B_0$ & $C_0(B_0)$ & $\beta$ \\
        \midrule
        S            & 2,440 & 7,292  & 42 \\
        S2: HQC-128  & 3,660 & 10,952 & $-2$ \\
        S3: Control  & 2,440 & 7,292  & 49 \\
        S3: Treatment& 3,660 & 10,952 & 49 \\
        \bottomrule
    \end{tabular}
\end{table}

The initial HQC-128 calibration at nominal zero RTT prematurely separates the first server datagram. Repeating it at 50\,ms reveals a 1,260-byte companion datagram and a discrepancy with the original all-byte first-burst criterion. Before the main timing measurements, the predictor is revised to account separately for this datagram, giving an effective correction of $1{,}258-1{,}260=-2$ bytes in S2. In S3, both arms use a charged-flight correction of 49 bytes. This empirical convention does not redefine QUIC's normative amplification constraint: neither the sender's live amplification counter nor its address-validation instant is directly instrumented.

Assuming that the reference flight fits within the modeled capacity, the first transition is predicted at

\begin{equation}
    x_{\mathrm{QUIC}}^{*}(B_0)
    =
    \left\lfloor
        \frac{C_0(B_0)-\beta}{\rho}
        -A_0-s_{\mathrm{K}}-s_a
    \right\rfloor+1.
    \label{eq:quic_threshold}
\end{equation}

The competing window-only rule replaces $C_0(B_0)$ with $W_0$. For an enlarged initial client flight $B_0'$ with unchanged server cryptographic configuration and calibration parameters, the continuous threshold displacement is

\begin{align}
    \Delta x_{\mathrm{cont}}^{*}
        &=\frac{C_0(B_0')-C_0(B_0)}{\rho},
        \label{eq:quic_threshold_shift}\\
        &=\frac{3(B_0'-B_0)}{\rho},
        \label{eq:quic_amp_shift}
\end{align}

where the second equality holds when the amplification-related term remains binding in both configurations. Increasing $B_0$ from 2,440 to 3,660 bytes predicts a displacement of approximately 3,529.4 certificate bytes. The corresponding integer displacement is
\[
    \Delta x_{\mathrm{pred}}^{*}
    =x_{\mathrm{QUIC}}^{*}(B_0')-x_{\mathrm{QUIC}}^{*}(B_0).
\]
The S3 calibration gives integer thresholds of 5,471 and 9,000 bytes for X448+\mlkem{}-768 and ECDSA P-384. The model also predicts saturation once $W_0$ becomes the binding constraint, although this regime is not separately validated experimentally.

\subsection{Threshold predictions and subsequent transmission rounds}
\label{subsec:model_predictions}

To extend the TLS predictor beyond the first transition, let $n_1(x)=\min\{w,N_{\mathrm{sep}}(x)\}$ denote the number of segments retained from the ordered writes in the initial round, and let $P_1(x)$ denote their total payload. Queued bytes are assumed to be repacked into full-sized segments, except possibly the last. Under a doubling-window approximation,

\begin{align}
    N_{\mathrm{eff}}(x)
        &=n_1(x)+\left\lceil
        \frac{F_{\mathrm{TLS}}(x)-P_1(x)}{m}
        \right\rceil,
        \label{eq:tls_effective_segments}\\
    r_{\mathrm{TLS}}(x)
        &=\min_{\substack{j\in\mathbb{Z}_{\geq0}\\
        N_{\mathrm{eff}}(x)\leq w(2^{j+1}-1)}} j,
        \label{eq:tls_rounds}
\end{align}

The nominal byte-based extension uses $N_{\mathrm{byte}}(x)$ instead of $N_{\mathrm{eff}}(x)$.

For QUIC, the frozen approximation assigns capacity $C_0(B_0)$ to the first burst and subsequent growth from $W_0$:

\begin{align}
    G_j(B_0)&=C_0(B_0)+W_0(2^{j+1}-2),
    \label{eq:quic_cumulative_capacity}\\
    r_{\mathrm{QUIC}}(x;B_0)
        &=\min_{\substack{j\in\mathbb{Z}_{\geq0}\\
        F_{\mathrm{QUIC}}(x)\leq G_j(B_0)}} j.
        \label{eq:quic_rounds}
\end{align}

These later-round expressions approximate rather than reproduce transport congestion-control evolution. In particular, subsequent QUIC transmission also depends on incoming client traffic, address validation, and acknowledgements.

The controlled experiments evaluate first-transition localization, threshold displacement under capacity interventions, and the accuracy of the subsequent-round approximations. The numerical predictions are retained from the corresponding frozen prediction files \cite{artifact_repo}.

\section{Experimental validation of transport thresholds}
\label{sec:tests}

The controlled experiments evaluate the localization of latency transitions, their displacement under transmission-capacity interventions, and the accuracy of the subsequent-round approximations. Table~\ref{tab:thresholds} summarizes the first-transition results across nine configurations. The observed brackets are bounded by adjacent tested certificate sizes and represent experimental resolution rather than statistical confidence intervals.

\begin{table*}[t]
    \centering
    \small
    \setlength{\tabcolsep}{5pt}
    \caption{Predicted and observed first latency transitions
    in DER-encoded certificate-chain bytes. Alternative
    predictions use nominal byte accounting (S/TLS), an
    unchanged ten-segment window (S2/TLS), window-only
    accounting (S/QUIC), or an unchanged initial
    client-flight budget (S2/S3 QUIC).}
    \label{tab:thresholds}

    \begin{tabular}{@{}llrrr@{}}
        \toprule
        \textbf{Campaign} &
        \textbf{Configuration} &
        \textbf{Observed bracket} &
        \textbf{Refined prediction} &
        \textbf{Alternative} \\
        \midrule

        S, TLS
            & MTU 1500, IW10
            & $(11{,}300,11{,}650]$
            & 11,477 & 12,966 \\

        S, TLS
            & MTU 1280, IW10
            & $(8{,}600,9{,}100]$
            & 8,929 & 10,766 \\

        S2, TLS
            & MTU 1500, IW4
            & $(3{,}700,4{,}300]$
            & 4,030 & 11,477 \\

        S2, TLS
            & MTU 1500, IW20
            & $(24{,}450,25{,}050]$
            & 24,790 & 11,477 \\

        \midrule

        S, QUIC
            & A: X448+\mlkem{}-768
            & $(5{,}150,5{,}750]$
            & 5,478 & 10,211 \\

        S, QUIC
            & B: X25519+\mlkem{}-512
            & $(5{,}500,6{,}100]$
            & 5,861 & 10,594 \\

        S2, QUIC
            & C: HQC-128
            & $(5{,}400,6{,}000]$
            & 5,736 & 2,206 \\

        S3, QUIC
            & Original client flight
            & $(5{,}100,5{,}700]$
            & 5,471 & 5,471 \\

        S3, QUIC
            & Enlarged client flight
            & $(8{,}650,9{,}250]$
            & 9,000 & 5,471 \\

        \bottomrule
    \end{tabular}
\end{table*}

\subsection{Certificate-size thresholds in TLS}
\label{subsec:tls_threshold_results}

At both MTUs investigated in campaign~S, the observed first-transition brackets contain the write-aware predictions but exclude the nominal byte-based predictions (Table~\ref{tab:thresholds}). At MTU~1500, the four discriminating certificate sizes between 11,650 and 12,800 bytes produce slopes between 0.997 and 1.005 despite the absence of an additional predicted round under nominal byte accounting. The four discriminating sizes at MTU~1280 exhibit similar behavior. Across both MTUs, all eight discriminating cells satisfy the registered interval criterion for the write-aware rule and reject the byte-based alternative. These cells characterize two threshold boundaries rather than eight independent validations.

\begin{figure*}[t]
    \centering
    \includegraphics[width=0.98\textwidth]
    {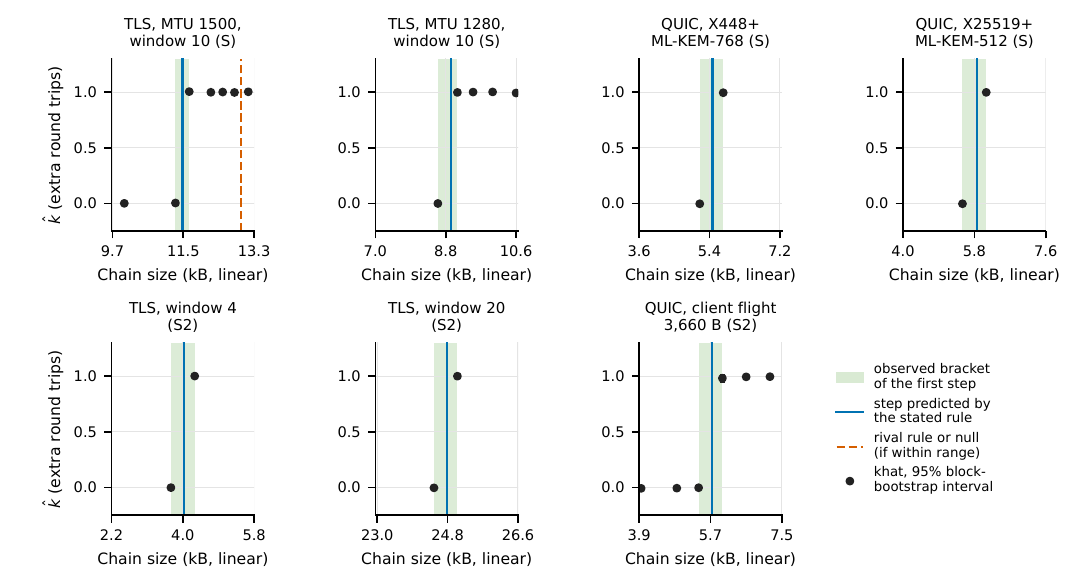}
    \caption{First latency transitions in campaigns S and S2.
    Points show measured slopes with pointwise 95\,\%
    block-bootstrap intervals. Shaded regions indicate
    observed brackets; solid and dashed lines indicate
    refined and alternative predictions, respectively.}
    \label{fig:first_step_zoom}
\end{figure*}

Packet captures support the segment-occupancy interpretation. At a certificate size of 11,650 bytes, the complete TLS server flight contains 13,165 bytes, below the nominal initial capacity of 14,480 bytes. Nevertheless, only 12,958 bytes are transmitted in the first round, leaving 207 bytes until feedback arrives. The measured slope is $1.005$ (95\,\% CI: $[0.998,1.011]$), consistent with the write-aware prediction.

The initial-window interventions further support the predicted threshold displacement. Both the four- and twenty-segment configurations yield observed brackets containing their write-aware predictions, with all five primary discriminating cells in each intervention favoring the configured-window prediction over the unchanged ten-segment alternative. However, nominal byte accounting with a four-segment window predicts a threshold of 4,278 bytes, also within the observed bracket. This configuration alone therefore cannot distinguish the two accounting rules, although the combined results favor the write-aware predictor.

The unpadded \mldsa{}-65 configurations confirm the relevance of these observations to actual post-quantum authentication. At MTU~1500, the authentication slope is $1.003$ ($[0.998,1.009]$) with a four-segment window, remains close to zero with ten segments, and becomes $-0.001$ ($[-0.005,0.003]$) with twenty segments. The exploratory chain-depth experiment provides complementary evidence: introducing a second certificate level with X448+\mlkem{}-768 increases the \mldsa{}-65 server flight to approximately 15,752 bytes, yielding a normalized authentication contrast of $0.95$ ($[0.94,0.96]$) RTT equivalents at 50\,ms RTT.

The subsequent-round approximation also locates the second TLS transitions for IW10 and IW4, with predictions of 41,634 and 15,614 bytes within the respective observed brackets $(41{,}400,41{,}800]$ and $(15{,}250,15{,}850]$. The IW20 prediction of 83,863 bytes lies beyond the experimental grid, which ends at 46,000 bytes, and remains unvalidated. Furthermore, at certificate sizes of 41,300 and 41,900 bytes in the IW20 experiment, the captured first-round payload is 27,815 bytes rather than the predicted 27,567 bytes. This unexplained 248-byte discrepancy limits exact byte-level reconstruction, although segment occupancy and transmission-round counts agree with the predictions.

\subsection{First and subsequent transmission thresholds in QUIC}
\label{subsec:quic_threshold_results}

The two QUIC families in campaign~S share an initial client flight of 2,440 bytes. Their observed first-transition brackets contain the calibrated first-burst predictions but exclude the window-only alternatives. All eight primary discriminating cells exhibit slopes between 0.995 and 1.000 and satisfy the registered criterion for the empirical rule. Since packet calibration had already disfavored window-only accounting, the timing results validate the quantitative threshold locations rather than independently identify the transmission constraint.

With HQC-128 in campaign~S2, the initial client flight increases to 3,660 bytes. The observed transition contains the calibrated prediction of 5,736 bytes, whereas predictions retaining the smaller client budget (2,206 bytes) or using window-only accounting (6,939 bytes) lie outside the bracket. All five primary discriminating cells support the calibrated intervention rule.

In a representative capped HQC-128 calibration flow, the reconstructed first burst contains 12,212 server UDP payload bytes following an initial client flight of 3,660 bytes. Separating the 1,260-byte companion datagram gives the modeled charged quantity of 10,952 bytes. The complete server payload nevertheless exceeds three times the initial client payload by 1,232 bytes, so the original all-byte calibration criterion is not satisfied as formulated. The accounting revision precedes the main timing measurements. This observation does not establish an anti-amplification violation, since the sender's validation state, internal amplification counter, and evolving allowance are not directly observed. Moreover, changing the key-establishment mechanism affects both client and server flights.

Unlike the first-transition predictions, the subsequent-round approximation fails in both QUIC families of campaign~S. The predicted second thresholds of 29,007 and 29,390 bytes lie outside the respective observed brackets $(13{,}700,28{,}550]$ and $(14{,}100,28{,}950]$. At their upper endpoints, the measured slopes are already $2.035$ ($[2.028,2.042]$) and $2.031$ ($[2.024,2.037]$). The window-only predictions also exceed these upper endpoints. These observations reject the subsequent-round approximation in Eq.~\eqref{eq:quic_cumulative_capacity}, whose unconditional capacity growth does not capture the effects of additional client traffic, acknowledgements, or address-validation behavior. The available measurements do not isolate the mechanism responsible for the discrepancy.

\subsection{Controlled displacement of the QUIC threshold}
\label{subsec:clienthello_results}

Campaign~S3 isolates the ClientHello intervention from changes in the server's cryptographic configuration. A 1,450-byte private extension increases the initial client flight from two to three 1,220-byte datagrams, while retaining X448+\mlkem{}-768, server credentials, and certificate-size targets. The arms use interleaved blocks with distinct randomization seeds.

The observed first-transition brackets contain the frozen control and treatment predictions of 5,471 and 9,000 bytes, respectively. The predicted integer displacement $\Delta x^{*}_{\mathrm{pred}}=3{,}529$ bytes is compatible with the experimentally bounded displacement

\begin{equation}
    2{,}950 < \Delta x^{*}_{\mathrm{obs}} < 4{,}150
    \qquad \text{bytes}.
    \label{eq:observed_shift_bounds}
\end{equation}

The difference between the bracket midpoints is 3,550 bytes, a descriptive quantity rather than an exact measurement of the displacement.

\begin{figure*}[t]
    \centering
    \includegraphics[width=0.95\textwidth]
    {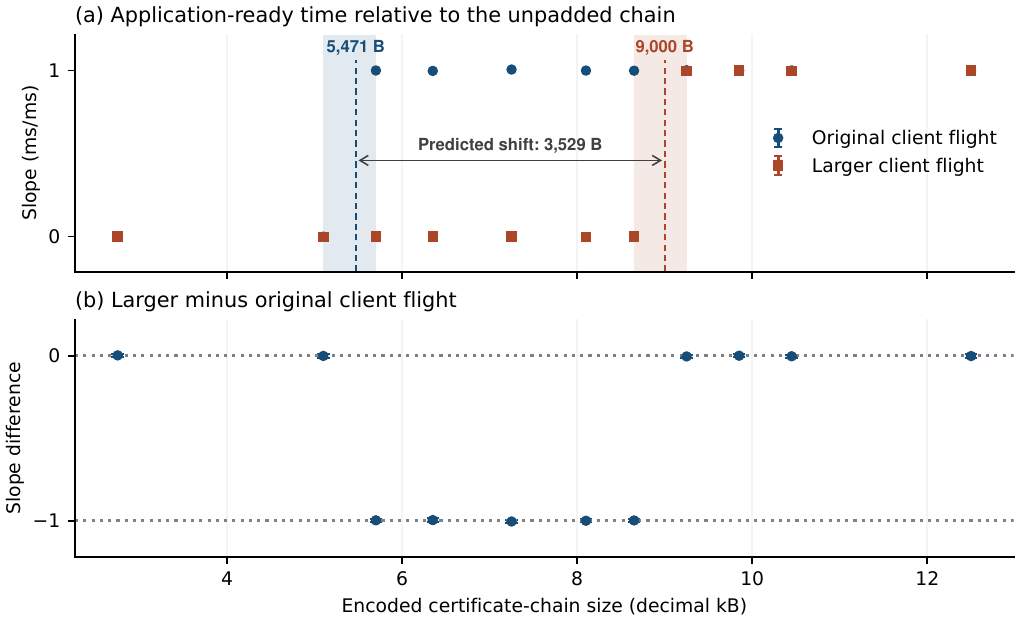}
    \caption{QUIC threshold displacement under the ClientHello
    intervention. Panel (a) shows estimated slopes with
    pointwise 95\,\% block-bootstrap confidence intervals.
    Vertical dashed lines indicate the pre-registered
    threshold predictions, while shaded regions represent
    the experimentally observed threshold brackets.
    The horizontal arrow indicates the predicted displacement
    of 3,529 certificate bytes.
    Panel (b) shows post hoc paired slope differences with
    exploratory simultaneous 95\,\% bands based on circular
    runs of four consecutive block pairs.}
    \label{fig:shift}
\end{figure*}

The registered between-arm analysis compares slopes relative to the unpadded classical reference within each arm and evaluates

\begin{equation}
    \Delta\hat{k}(x)
    =
    \hat{k}_{\mathrm{treatment}}(x)
    -
    \hat{k}_{\mathrm{control}}(x),
    \label{eq:s3_contrast}
\end{equation}

using the uncertainty calculation in Section~\ref{subsec:stats}. At the five prespecified discriminating sizes (5,700, 6,350, 7,250, 8,100, and 8,650 bytes), the slope differences range from $-1.0048$ to $-0.9965$, with all five registered intervals entirely within $[-1.25,-0.75]$. The remaining six padded sizes exhibit differences close to zero, consistent with both arms occupying the same transmission regime. The unpadded \mldsa{}-65 configuration also exhibits the predicted reduction, with a contrast of $-1.0014$ ($[-1.0075,-0.9953]$).

Each arm contributes 5,200 timing observations and 600 captured flows, all captures exhibiting the intended initial client-flight size. However, the intervention also induces a 1,260-byte companion server datagram absent from the control arm. Across twelve non-reference cells, the received-byte residual relative to the charged-flight prediction ranges from $-16$ to 21 bytes in the control arm and from 1,239 to 1,274 bytes in the treatment arm. Subtracting the companion datagram reduces the latter range to $[-21,14]$ bytes. This agreement supports the empirical accounting convention but does not isolate the internal amplification allowance as the sole cause of the displacement.

The reconstructed all-byte accounting also depends on the inferred validation cutoff. At the nominal cutoff, the reconstructed allowance is exceeded in 0/600 control and 300/600 treatment flows; shifting the cutoff one millisecond later changes these counts to 274/600 and 304/600. The intervention therefore establishes the system-level effect of enlarging the ClientHello, including associated acknowledgement traffic, rather than uniquely identifying the internal transport mechanism.

\subsection{Robustness and scope of the experimental validation}
\label{subsec:threshold_robustness}

The registered family-level criteria support the refined predictions in campaigns~S and S2. In campaign~S, eighteen of twenty primary guard cells satisfy the common predictions; the two exceptions correspond to the unsuccessful predictions of the second QUIC latency transitions. Repeating the analysis with protocol-specific handshake timers preserves the first-transition classifications. Excluding block~12 of the IW4 experiment, affected by a host reboot, changes cell slopes by at most 0.003 without altering the decisions. Retrospective circular-block resampling with run lengths of one, two, four, and five preserves all fifteen S2 discriminating-cell classifications, with confidence-interval endpoints within at most 0.016 RTT equivalents of the nearest predicted integer (\texttt{posthoc\_blocs.py}, seed 20261205 \cite{artifact_repo}).

For S3, a post hoc analysis matches interleaved blocks by index and uses 20,000 paired block resamples (same script and seed; the data of Fig.~\ref{fig:shift}(b) are in the repository \cite{artifact_repo}). Simultaneous bands are obtained from the 95th percentile of the maximum absolute centered deviation across the eleven padded sizes and the unpadded post-quantum configuration. Circular runs of four consecutive block pairs yield a common half-width of approximately 0.010 RTT equivalents (Fig.~\ref{fig:shift}); run lengths of one, two, and five preserve the same classifications. These analyses support the robustness of the registered decisions but neither replace the primary between-arm inference nor constitute independent experimental replications. Short execution periods also limit conclusions about longer-term drift.

Overall, the experiments support the first-transition predictions across the nine configurations, while rejecting the subsequent-round approximation for the two evaluated QUIC families. The TLS results support implementation-aware segment accounting, and the QUIC intervention validates the predicted threshold displacement without establishing a unique internal mechanism.

\section{Handshake optimization mechanisms}
\label{sec:resumption}

The preceding experiments establish how increasing certificate-chain sizes can introduce additional feedback-dependent latency. We now examine the reverse effect through session resumption and certificate compression, investigating whether reducing authentication traffic removes the corresponding transmission-round penalty.

\subsection{Session resumption}
\label{subsec:resumption_results}

Session resumption avoids repeating certificate-based authentication while retaining ephemeral key establishment in the evaluated configurations. According to the transmission model, its delay-dependent benefit should be substantial when the full server flight exceeds the initial transmission capacity, but smaller when the flight already fits within it.

\begin{figure*}[t]
    \centering
    \includegraphics[width=0.88\textwidth]
    {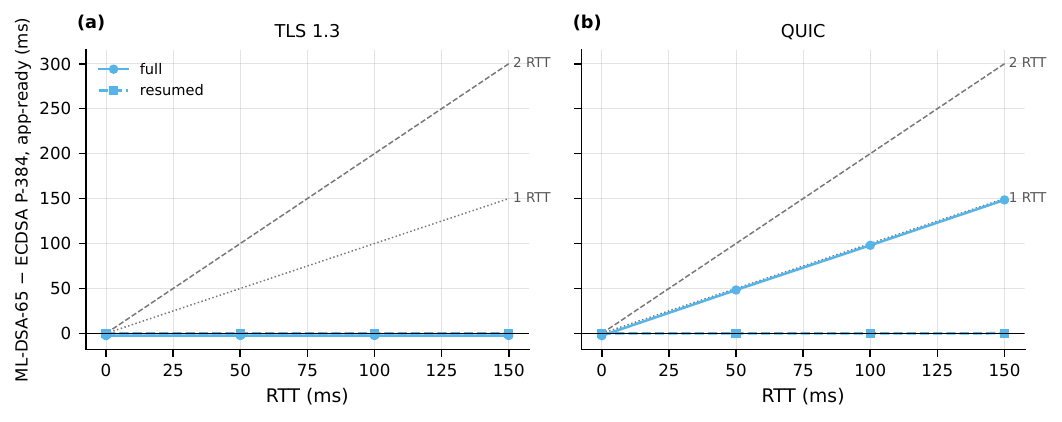}
    \caption{Authentication latency contrast between
    \mldsa{}-65 and ECDSA P-384 in full and resumed
    handshakes with X448+\mlkem{}-768 in TLS and QUIC
    under loss-free conditions. Dotted lines indicate
    one and two RTT equivalents.}
    \label{fig:resume}
\end{figure*}

Figure~\ref{fig:resume} illustrates this distinction for X448+\mlkem{}-768. In QUIC, the authentication slope decreases from $1.006$ (95\,\% CI: $[1.004,1.009]$) to $0.001$ ($[-0.001,0.003]$). The reduction of $1.005$ ($[1.003,1.008]$) satisfies the registered acceptance band $[0.80,1.20]$. Resumption saves 52.2, 102.4, and 152.5\,ms with \mldsa{}-65 at RTTs of 50, 100, and 150\,ms, respectively. At 50\,ms RTT, the median resumed latencies associated with \mldsa{}-65 and ECDSA P-384 are nearly identical (111.1 and 111.2\,ms).

In TLS, both full and resumed authentication slopes remain close to zero, and the corresponding latency savings are only 0.8--1.0\,ms at non-zero RTTs. Nevertheless, at 50\,ms RTT, resumption reduces the median received-byte counter from 10,215 to 1,353 bytes in TLS and from 10,637 to 2,440 bytes in QUIC, corresponding to reductions of 86.8\,\% and 77.1\,\%, respectively. The larger relative byte saving in TLS therefore yields a smaller latency benefit, consistent with its full handshake already fitting within the initial transmission window.

With HQC-192, resumption reduces the authentication slope from $0.764$ ($[0.759,0.768]$) to $-0.002$ ($[-0.007,0.003]$) in TLS, and from $0.893$ ($[0.836,0.953]$) to $0.007$ ($[-0.003,0.020]$) in QUIC. The smaller full-handshake slopes, fitted over all four RTT values including zero, are consistent with the apparent processing overlap described in Section~\ref{subsec:latency_model}. However, at nominal zero RTT and with ECDSA P-384, the HQC-192 latency excess relative to X448+\mlkem{}-768 persists after resumption: 87.1 versus 87.7\,ms in TLS and 86.1 versus 86.2\,ms in QUIC for full and resumed handshakes, respectively. These are connection-level latency differences rather than isolated KEM execution times.

In the audited subset, all 5,600 scheduled resumption attempts per protocol complete successfully. All TLS attempts resume, compared with 5,543 in QUIC (98.98\,\%; retrospective 95\,\% block-bootstrap CI: $[98.80,99.16]\,\%$, computed with \texttt{posthoc\_resume\_ci.py} \cite{artifact_repo}). The remaining 57 QUIC attempts fall back to full handshakes. At 5\,\% nominal loss, QUIC resumption proportions range from 94.7 to 97.0\,\% across configurations. The primary latency analysis classifies connections by their actual handshake mode and therefore does not estimate unconditional benefits across all scheduled resumptions. The packet-level cause of the fallbacks remains unresolved. Resumption also reduces the loss sensitivity of the QUIC authentication contrast by 2.10\,ms per percentage point of nominal loss ($[0.36,4.34]$), supporting the registered directional prediction. These results do not quantify zero-RTT application-data transmission benefits.

\subsection{Certificate compression}
\label{sec:compression}

Campaign~B2 evaluates zlib, Brotli, and Zstandard certificate compression in TLS \cite{rfc8879}, distinguishing enabled compression from actual transmission of a \texttt{CompressedCertificate} message (handshake type~25). For a fixed certificate and key-establishment configuration, the latency change associated with compression algorithm $h$ is

\begin{equation}
    \Delta t_{\mathrm{comp},h}(R)=t_{\mathrm{comp},h}(R)-t_{\mathrm{comp},0}(R),
    \label{eq:compression_latency_change}
\end{equation}

where $t_{\mathrm{comp},h}(R)$ and $t_{\mathrm{comp},0}(R)$ are the means of within-block median application-ready times with compression algorithm $h$ enabled and with compression disabled, respectively. The fitted slope $\hat{\gamma}_h$ characterizes the delay-dependent compression effect rather than the authentication contrast in Eq.~\eqref{eq:D}. A slope near $-1$ is consistent with removing one feedback-dependent transmission round.

The padded classical controls with X448+\mlkem{}-768 represent two transmission regimes: the 16,000-byte chain produces a flight exceeding the initial transmission capacity, whereas the 8,700-byte chain already fits within it. Active compression is verified through handshake-message types for the zlib and Brotli controls. Table~\ref{tab:comp} summarizes the results for all three algorithms.

\begin{table*}[t]
    \centering
    \small
    \setlength{\tabcolsep}{6pt}
    \caption{Certificate compression of padded classical
    chains in TLS with X448+\mlkem{}-768. Byte gains
    refer to received-byte counters. Latency changes
    are evaluated at 50\,ms RTT; slope intervals are
    pointwise 95\,\% block-bootstrap intervals.}
    \label{tab:comp}

    \begin{tabular}{@{}llrrc@{}}
        \toprule
        \textbf{Chain size} &
        \textbf{Algorithm} &
        \textbf{Byte gain (B)} &
        $\Delta t_{\mathrm{comp},h}(50)$ \textbf{(ms)} &
        $\hat{\gamma}_h$ \textbf{(95\,\% CI)} \\
        \midrule

        16,000 B & Brotli
            & 15,469 & $-49.0$
            & $-0.988$ $\ci{-0.997}{-0.979}$ \\

                 & zlib
            & 15,460 & $-49.4$
            & $-0.997$ $\ci{-1.008}{-0.985}$ \\

                 & Zstandard
            & 15,537 & $-49.5$
            & $-0.999$ $\ci{-1.007}{-0.992}$ \\

        \midrule

        8,700 B & Brotli
            & 8,171 & $+0.8$
            & $0.004$ $\ci{-0.002}{0.010}$ \\

                & zlib
            & 8,193 & $+0.4$
            & $-0.004$ $\ci{-0.012}{0.003}$ \\

                & Zstandard
            & 8,237 & $+0.3$
            & $-0.006$ $\ci{-0.013}{0.001}$ \\

        \bottomrule
    \end{tabular}
\end{table*}

Despite substantial byte savings for both controls, compression removes approximately one RTT equivalent only for the larger chain. All three corresponding slope intervals satisfy the registered band $[-1.30,-0.70]$, while those of the smaller chain remain within $[-0.15,0.15]$. With HQC-192, the larger key-establishment material places even the 8,700-byte control beyond the initial transmission capacity. Compression then saves 8.9--10.7\,ms at 50\,ms RTT, with similar savings for the larger control. The smaller gains relative to the hybrid \mlkem{} configuration are consistent with the descriptive overlap model in Eq.~\eqref{eq:overlap}, although the underlying processing mechanism remains unidentified.

For ordinary \mldsa{}-65 chains, the evaluated TLS implementation transmits uncompressed certificate messages at both chain depths, resulting in negligible byte gains and near-zero compression-effect slopes. This observation does not establish intrinsic incompressibility. Offline compression saves at most 37 bytes for a single-certificate message extracted from a demonstration capture and 13 bytes for a regenerated single-certificate message. For a regenerated two-level message of 11,046 bytes, savings range from 151 to 198 bytes (1.4--1.8\,\%). Even subtracting the largest saving from the representative 15,752-byte server flight leaves 15,554 bytes, above the nominal initial capacity of 14,480 bytes. Thus, the observed offline savings would be insufficient to remove the transmission-round penalty in this illustrative configuration. The regenerated chains use different keys from the original experiments, and the reason for not transmitting compressed two-level messages remains unresolved.

At nominal zero RTT, active compression increases application-ready time by 0.43--0.51\,ms for the larger padded control and 0.57--0.63\,ms for the smaller one. Since certificates are pre-compressed by the server, these measurements do not isolate compression or decompression CPU time. Moreover, the registered near-zero-RTT cost criterion (C5) is numerically satisfied on \mldsa{}-65 connections for which compression is inactive, and therefore does not validate active compression overhead. The positive controls provide exploratory evidence of this cost instead. Compression is not evaluated in QUIC because the feature is disabled in the investigated build.

\section{Computational overhead and service capacity}
\label{sec:cpu}

Removing feedback-dependent transmission penalties does not necessarily eliminate the computational constraints of post-quantum connection establishment. We examine these constraints through endpoint processing costs, successful handshake throughput, and connection completion under concurrent load.

\subsection{Cryptographic processing and endpoint costs}
\label{subsec:computational_cost}

At nominal zero RTT without packet loss, replacing ECDSA with \mldsa{} changes measured server CPU time by less than the approximately 0.3-ms measurement resolution, while client CPU time decreases by 1.7--2.0\,ms in parameter groups L3 and L5. Isolated benchmarks give signing and verification times of 171.6 and 65.1\,$\mu$s for \mldsa{}-65, compared with 339.4 and 718.6\,$\mu$s for ECDSA P-384. These benchmarks provide contextual evidence rather than a quantitative decomposition of handshake costs, since their processor-frequency settings were not recorded.

Key establishment produces substantially larger differences. Replacing pure \mlkem{}-768 with HQC-192 increases measured client and server CPU time by approximately 52 and 38\,ms, respectively. Additional isolated benchmarks conducted on 15 November 2026, using one logical CPU, the performance governor, and disabled turbo boost, give HQC-192 key-generation, encapsulation, and decapsulation times of $12.612\pm0.057$, $25.303\pm0.028$, and $39.072\pm0.233$\,ms, respectively. The corresponding \mlkem{}-768 times are $32.4\pm0.9$, $27.8\pm0.8$, and $26.6\pm0.9$\,$\mu$s. Values are means and standard deviations over five ten-second runs.

The combined HQC-192 key-generation and decapsulation time (51.7\,ms) is close to the measured client-side CPU surcharge, whereas the server-side surcharge exceeds the isolated encapsulation time by approximately 13\,ms. This discrepancy cannot be resolved without tracing cryptographic operations within the handshake processes. The measurements characterize the portable round-four HQC implementation in liboqs~0.12.0 \cite{liboqs_hqc}, rather than intrinsic performance bounds for HQC.

A similar distinction arises in mutual authentication: introducing \mldsa{} client authentication in TLS increases client CPU time by approximately 34--74\,ms across the evaluated configurations, substantially exceeding isolated signing costs. The additional processing responsible for this increase remains unidentified.

\subsection{Server capacity and marginal CPU demand}
\label{sec:load}

Campaign~B3 evaluates concurrent connection establishment using one logical server CPU, nominal zero RTT, and no packet loss. The client-utilization guard is satisfied in all 160 block-level observations at maximum concurrency. The results characterize server capacity under the evaluated closed-loop workload rather than an independent open-loop arrival process \cite{schroeder2006open}.

\begin{figure*}[t]
    \centering
    \includegraphics[width=0.92\textwidth]
    {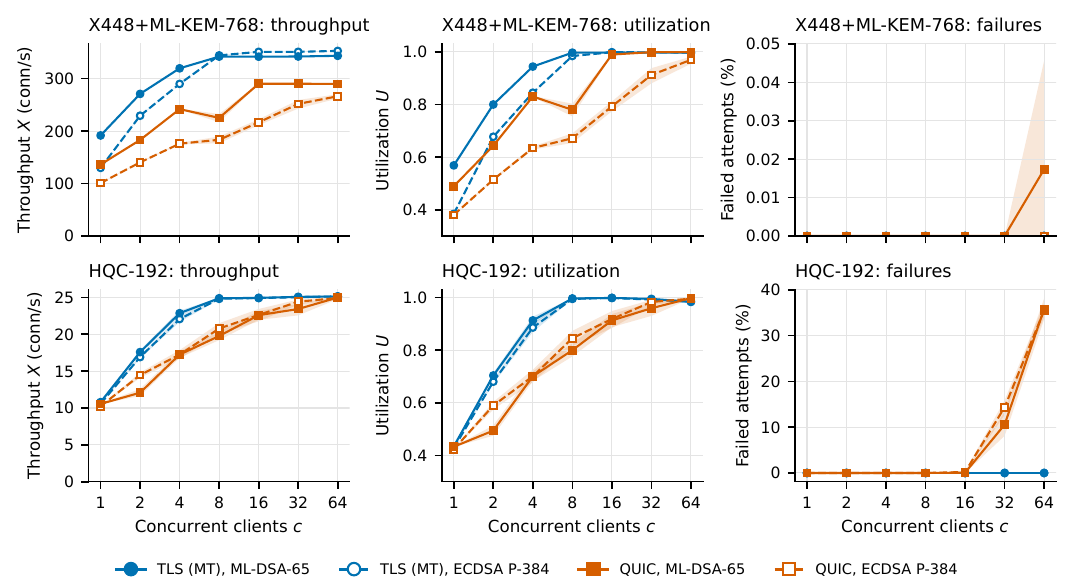}
    \caption{Successful throughput, server CPU utilization,
    and connection failures under concurrent load with
    X448+\mlkem{}-768 (top) and HQC-192 (bottom).
    Measurements use one logical server CPU, nominal
    zero RTT, and no packet loss. TLS uses the
    multithreaded server. Lines represent block means ($X$ and $U$ on the axes denote
    $\overline{X}(c)$ and $\overline{U}(c)$),
    with pointwise 95\,\% block-bootstrap intervals.}
    \label{fig:load}
\end{figure*}

Figure~\ref{fig:load} shows the evolution of successful throughput, CPU utilization, and connection failures with concurrency. Table~\ref{tab:load} summarizes the results at 64 workers, together with marginal CPU-demand estimates obtained from unsaturated load levels.

\begin{table*}[t]
    \centering
    \small
    \setlength{\tabcolsep}{4pt}
    \caption{Mean successful throughput $\overline{X}(64)$ (connections/s),
    mean normalized server CPU utilization $\overline{U}(64)$, and mean
    block-level failure proportions at concurrency 64.
    Mean marginal CPU demand $\overline{S}$ is computed over
    the indicated number of blocks with eligible unsaturated load levels.
    Other quantities use all 20 blocks.
    ECDSA denotes ECDSA P-384.}
    \label{tab:load}

    \begin{tabular}{@{}lllrrrrr@{}}
        \toprule

        \textbf{Protocol} &
        \textbf{Signature} &
        \textbf{Key establishment} &
        $\overline{X}(64)$ &
        $\overline{U}(64)$ &
        $\overline{S}$ \textbf{(ms)} &
        \textbf{Blocks} &
        \textbf{Failure (\%)} \\

        \midrule

        TLS (MT) &
        ECDSA &
        X448+\mlkem{}-768 &
        352.9 & 0.997 & 2.89 & 20/20 & 0 \\

        TLS (MT) &
        \mldsa{}-65 &
        X448+\mlkem{}-768 &
        343.5 & 0.997 & 2.92 & 19/20 & 0 \\

        TLS (MT) &
        ECDSA &
        HQC-192 &
        25.2 & 0.985 & 39.71 & 12/20 & 0 \\

        TLS (MT) &
        \mldsa{}-65 &
        HQC-192 &
        25.1 & 0.983 & 39.72 & 4/20 & 0 \\

        \midrule

        QUIC &
        ECDSA &
        X448+\mlkem{}-768 &
        266.4 & 0.970 & 3.54 & 20/20 & 0 \\

        QUIC &
        \mldsa{}-65 &
        X448+\mlkem{}-768 &
        289.9 & 0.999 & 3.24 & 20/20 & 0.02 \\

        QUIC &
        ECDSA &
        HQC-192 &
        24.9 & 0.996 & 39.78 & 20/20 & 35.5 \\

        QUIC &
        \mldsa{}-65 &
        HQC-192 &
        25.0 & 0.998 & 39.88 & 20/20 & 35.9 \\

        \bottomrule
    \end{tabular}
\end{table*}

Key establishment affects throughput substantially more than authentication. With ECDSA P-384, the TLS throughput ratio between X448+\mlkem{}-768 and pure HQC-192 is 14.03 (95\,\% CI: $[13.96,14.10]$), with a comparable difference in QUIC. These ratios compare complete handshake configurations rather than isolated KEMs.

With hybrid \mlkem{}, replacing ECDSA P-384 with \mldsa{}-65 gives throughput ratios of $0.973$ ($[0.972,0.975]$) in TLS and $1.088$ ($[1.074,1.104]$) in QUIC. The latter advantage decreases from 8.8\,\% to approximately 5.7\,\% after descriptive normalization by server utilization. The opposite effects observed in TLS and QUIC preclude a protocol-independent conclusion regarding the capacity impact of \mldsa{}.

Let $U_b(c)$ and $X_b(c)$ denote normalized server utilization and successful throughput in block $b$ at concurrency $c$. For $p$ allocated logical CPUs, marginal CPU demand is estimated through

\begin{equation}
    pU_b(c)
    \approx
    a_b+\frac{S_b}{1000}X_b(c),
    \label{eq:marginal_cpu_regression}
\end{equation}

where $a_b$ accounts for background CPU demand and $S_b$ is the estimated marginal CPU demand in milliseconds per successful connection. The regression uses eligible load levels with server utilization below 85\,\%, positive throughput, and at least three distinct throughput values per block.

Estimated marginal demand ranges from 2.9 to 3.5\,ms for hybrid \mlkem{} and from 39.7 to 39.9\,ms for HQC-192. Early saturation limits estimation for TLS with \mldsa{}-65 and HQC-192 to four blocks. A post hoc regression pooling eligible observations gives 39.62\,ms ($[39.50,39.76]$), close to the primary estimate of 39.72\,ms, without eliminating its conditional nature.

Let $\overline{S}$ denote the mean of $S_b$ over eligible blocks, and let $\overline{X}(c)$ and $\overline{U}(c)$ denote the block means of successful throughput and normalized server utilization at concurrency $c$, respectively. For one logical CPU and negligible background demand, the approximate saturated throughput and the dimensionless consistency indicator are

\begin{align}
    X_{\mathrm{sat}}
        &\approx\frac{1000}{\overline{S}},
        \label{eq:cpu_capacity}\\
    \Psi(c)
        &=\frac{\overline{X}(c)\,\overline{S}}{1000}.
        \label{eq:cpu_utilization_product}
\end{align}

At concurrency 64, $\Psi(64)$ ranges from 0.938 to 1.018 across the eight configurations. A retrospective joint block bootstrap (\texttt{14\_recalcul\_charge\_joint.py} \cite{artifact_repo}) yields interval endpoints ranging from 0.927 to 1.021. This agreement supports a CPU-capacity interpretation but does not constitute independent causal evidence, since $\overline{S}$ is derived from throughput and utilization measurements. Moreover, marginal demand includes protocol and harness processing and may include resources consumed by unsuccessful attempts; it is not the isolated CPU cost of a successful handshake.

\subsection{Connection failures under concurrent load}
\label{subsec:load_failures}

With HQC-192, TLS and QUIC achieve similar successful throughput at high concurrency despite markedly different failure proportions. At concurrency 64, QUIC failure proportions reach 35.5\,\% with ECDSA P-384 and 35.9\,\% with \mldsa{}-65, with retrospective pointwise 95\,\% block-bootstrap intervals of $[34.1,37.0]\,\%$ and $[33.5,38.2]\,\%$, respectively. At concurrency levels up to 16, failure proportions remain below or equal to 0.21\,\%. No failures are observed in the corresponding TLS load experiments.

For a given observation interval, let $X$ denote the successful completion rate, $X_{\mathrm{all}}$ the completion rate of all attempts (both in connections per second), and $f$ the failure proportion among those attempts. Under steady-state conditions, assuming one outstanding attempt per worker, Little's law \cite{little1961} gives the following mean attempt duration $\overline{T}_{\mathrm{all}}$ in seconds:

\begin{align}
    X&=(1-f)X_{\mathrm{all}},
    \label{eq:successful_attempt_rate}\\
    \overline{T}_{\mathrm{all}}
        &=\frac{c}{X_{\mathrm{all}}}
        =\frac{c(1-f)}{X}.
        \label{eq:mean_attempt_duration}
\end{align}

All quantities in these expressions refer to the same observation interval and population of attempts, rather than separately averaged block-level statistics. Using $c/X$ as the mean attempt duration therefore introduces a relative overestimate of $f/(1-f)$, corresponding illustratively to 55--56\,\% for the reported high-concurrency QUIC--HQC failure proportions. Moreover, the mean duration of all attempts need not equal the mean latency of successful connections.

An additional five-block diagnostic experiment records 3,132 failures among 163,295 attempts, all occurring before connection establishment with the server transport error \texttt{CONNECTION\_REFUSED}. The pinned MsQuic source identifies several possible causes, including application-callback rejection, excessive worker queueing delay, and invalid transport parameters. Although the concurrency dependence is consistent with overload, the relevant internal state was not recorded, preventing identification of the precise trigger. The diagnostic experiment also exhibits more failures in the hybrid \mlkem{} configurations than campaign~B3, limiting direct quantitative comparison.

All eleven implemented load-related checks satisfy their acceptance criteria. However, four use bands revised after pilot measurements and two are descriptive point-value checks; they should not be interpreted as independent confirmations of the capacity model.

Reducing communication costs alone is therefore insufficient to guarantee service capacity: key-establishment processing limits successful throughput, and implementation-specific behavior under load affects connection completion.

\section{Discussion and limitations}
\label{sec:discussion}

\subsection{Interpretation and deployment implications}
\label{subsec:interpretation}
\label{subsec:deployment}

Previous studies have established that larger post-quantum
handshake messages can introduce additional round trips and
that increasing initial transmission capacity can mitigate
these penalties
\cite{sikeridis2020,sikeridis2020conext,sosnowski2023,
kampanakis2024,nawrocki2022,chou2026}.
Our contribution lies in predicting the certificate-size
thresholds at which these penalties arise and evaluating
their displacement through controlled transport interventions.
Unlike nominal-capacity models \cite{elhajj2026} or analyses
of individual message segmentation \cite{zhao2026}, our
approach accounts for the transmission requirements of the
complete server handshake flight, with predictions fixed
before latency measurements, conditional on packet-size
calibration.

The TLS results highlight the importance of effective
segment occupancy. At an MTU of 1,500 bytes and a ten-segment
initial window, the nominal and write-aware predictions
differ by 1,489 certificate bytes, with the latter consistent
with the observed transition. Validation across different
MTUs and initial windows supports the relevance of this
accounting approach. The distance between a deployed
certificate-chain size and the next predicted threshold
can therefore inform certificate management and algorithm
selection, particularly in high-latency networks, provided
that implementation-specific packetization is accounted for.

For QUIC, increasing the initial client flight by
1,220 bytes while retaining the server's cryptographic
configuration yields a predicted threshold displacement
of 3,529 certificate bytes, consistent with the observed
transition intervals. This result complements previous
studies of client Initial sizes and acknowledgement
behavior \cite{nawrocki2022,muecke2024}. However, the
associated acknowledgement traffic prevents exclusive
attribution to anti-amplification, while the unsuccessful
second-transition predictions highlight the limitations
of first-burst accounting. Larger TCP initial windows or
QUIC ClientHello messages must therefore be evaluated
against their potential congestion, serialization, and
loss-recovery costs.

The optimization experiments show that communication
savings yield substantial RTT-dependent latency benefits
when they change the transmission regime. The operational
effectiveness of resumption and compression consequently
depends on actual resumption rates, certificate
compressibility, and proximity to a threshold. The separate
concurrent-load experiments further identify computational
and connection-completion constraints. Post-quantum
deployment should therefore jointly consider certificate
management, transport configuration, cryptographic choices,
and server provisioning, balancing latency, CPU demand,
throughput, and connection reliability without weakening
authentication or address-validation guarantees.

\subsection{Limitations and threats to validity}
\label{sec:threats}

Each transport is evaluated using one software stack on
a single physical host, limiting the generalization of
numerical thresholds and capacity ratios. The OpenSSL fork
predates native post-quantum support in OpenSSL~3.5, and
the evaluated HQC implementation is the portable round-four
version in liboqs~0.12.0. More recent software environments
\cite{zhao2026,dubetskyy2026} may exhibit different
performance and packetization behavior. Furthermore,
artificially enlarged classical certificates do not capture
all structural, computational, and compressibility
properties of production chains, despite the supporting
unpadded post-quantum controls and chain-depth experiments.
Other post-quantum signature families are not systematically
investigated, and mutual authentication and certificate
compression are evaluated only in TLS.

Network emulation excludes cross traffic, variable
propagation delays, heterogeneous middleboxes, and
independent Internet paths. The principal threshold
experiments are loss-free at a fixed rate of 100\,Mbit/s,
while TCP offloading limits baseline TLS loss comparisons
to descriptive observations. The single-CPU, closed-loop
load experiments do not establish capacity under open-loop
arrivals, larger CPU allocations, or combined network
impairment and server overload.

Mechanistic interpretation is constrained by the absence
of direct instrumentation of the TCP congestion window,
QUIC amplification counter, and address-validation state.
The active TCP congestion-control algorithm was not
recorded, and the 248-byte TLS reconstruction discrepancy
remains unexplained. The empirical QUIC predictor does not
establish protocol conformance or uniquely identify the
mechanism responsible for threshold displacement.
The apparent HQC processing overlap and the precise cause
of QUIC connection refusals also remain unresolved.

Although statistical inference relies on experimental
blocks, the limited number of independent execution periods,
the relaxation of daily block restrictions, and the final
baseline kernel update restrict the assessment of
longer-term variability. Sensitivity analyses support
within-testbed robustness rather than independent replication.
Baseline comparisons and processing-overlap interpretations
are exploratory, whereas threshold predictions are evaluated
prospectively, conditional on calibration. Of the 46
numerical checks in campaigns~B1--B3, 27 use unrevised
interval-based criteria under informative conditions,
twelve use point-value criteria, four involve criteria
revised or introduced after pilot measurements, and three
concern inactive compression; these checks are neither
independent nor equally informative.

The transferable contribution is primarily methodological:
characterizing implementation-specific transport accounting,
establishing quantitative predictions, and evaluating them
through controlled interventions. The versioned repository
and data archive \cite{artifact_repo,dataset2026} support
reproduction and extension of this approach, whose broader
applicability requires validation across independent
implementations, hardware platforms, and operational networks.

\section{Conclusion}
\label{sec:conclusion}

This study demonstrates that the delay-dependent cost of post-quantum authentication in TLS~1.3 and QUIC depends not only on handshake-message sizes but also on their relationship with the effective transmission capacity available before further feedback.

For TLS, the write-aware predictor locates the first latency transition within the observed certificate-size intervals across all four tested combinations of MTU and initial congestion window. For QUIC, the calibrated first-burst model predicts a threshold displacement of 3,529 certificate bytes when the initial client flight increases from 2,440 to 3,660 bytes. The registered between-arm analysis establishes a reduction of approximately one RTT equivalent at all five discriminating certificate sizes, supported by a post hoc paired analysis. However, the associated acknowledgement traffic limits the mechanistic interpretation, and the subsequent-round approximation fails in both evaluated QUIC families.

Session resumption and certificate compression provide substantial RTT-dependent latency savings when they change the transmission regime, but do not necessarily eliminate computational bottlenecks. The evaluated HQC-192 implementation substantially reduces server capacity relative to X448+\mlkem{}-768, while the QUIC load experiments show that similar successful-throughput values can conceal markedly different failure proportions.

Beyond these implementation-specific results, the study provides a methodology for predicting and experimentally validating transport-induced latency thresholds. Further investigations across independent implementations, directly instrumented transport states, and operational networks are needed to establish its broader applicability.

\FloatBarrier


\section*{Statements and Declarations}

\subsection*{Data availability}

The experimental configurations, pre-registrations (git tags), execution and analysis scripts, and analysis outputs are available in the project repository \cite{artifact_repo} (MIT licence; version cited: tag \texttt{article-v1}). The complete raw measurements and packet captures are deposited in a versioned Zenodo archive \cite{dataset2026} (\zenododoi{}; all versions: \zenodoconcept{}) under the CC BY 4.0 licence, together with file manifests and SHA-256 checksums. Master randomization seeds, software versions, and step-by-step reproduction instructions, including the post hoc analyses, are given in \texttt{REPRODUCING.md} of the repository. The launch command lines of campaigns~A and B1--B3 were not archived verbatim; the guide gives equivalent commands.

\subsection*{Author contributions}

D.R.T. conducted the implementation and experiments, assisted by Y.B.M. H.T.K. led the methodology and supervision. D.R.T. and H.T.K. prepared and revised the manuscript. All authors contributed equally to the remaining aspects of the study and approved the final manuscript.

\subsection*{Use of AI-assisted tools}

Claude (Anthropic) and ChatGPT (OpenAI) were used to assist
with code development, statistical analysis scripts, data
visualization scripts, and language editing. The authors reviewed and verified
the AI-assisted outputs and take full responsibility for the
scientific content of the manuscript.

\subsection*{Competing interests}

The authors declare no competing interests.

\subsection*{Funding}

This research received no specific funding.

\end{document}